\documentclass[aps,prl,twocolumn,superscriptaddress,floatfix]{revtex4-2}
\usepackage{amsmath,amssymb,bm}
\usepackage{graphicx}
\usepackage{placeins}
\usepackage{needspace}
\usepackage[colorlinks=true,linkcolor=blue,citecolor=blue,urlcolor=blue]{hyperref}
\graphicspath{{figures/v16/}{figures/v14/}{figures/v13/}{figures/v12/}{figures/v11/}{figures/v10/}{figures/}}

\newcommand{\Hssh}{H_{\mathrm{SSH}}}
\newcommand{\ipr}{\mathrm{IPR}}

\renewcommand{\topfraction}{0.95}

\renewcommand{\textfraction}{0.05}
\renewcommand{\floatpagefraction}{0.85}

\begin{document}

\title{Erratic hybrid skin-topological effect}

\author{Xianqi Tong}
\email{xqtong@ujs.edu.cn}
\affiliation{Department of Physics, Jiangsu University, Zhenjiang 212013, China}
\author{Yi-Ling Zhang}
\email{ylzhang@gxnu.edu.cn}
\affiliation{Engineering Research Center of Advanced Functional Materials and Intelligent Sensing, Education Department of Guangxi Zhuang Autonomous Region, and Guangxi Key Laboratory of Nuclear Physics and Technology, Guangxi Normal University, Guilin 541004, China}
\author{Xiaosen Yang}
\affiliation{Department of Physics, Jiangsu University, Zhenjiang 212013, China}
\begingroup
\renewcommand{\thefootnote}{*}
\footnotetext{These authors contributed equally to this work.}
\endgroup
\date{\today}

\begin{abstract}
In the hybrid skin-topological effect, topological boundary states accumulate at corners while bulk states remain extended. Cancellation of nonreciprocity within each unit cell, however, does not generally protect the bulk against disorder. Here, an exactly solvable two-dimensional lattice is shown to support selective localization of topological boundary states under random nonreciprocity. A common parity-time-symmetric extension of the Su--Schrieffer--Heeger Hamiltonian separates the lattice into independent one-dimensional chains. Its real bulk eigenvalues yield removable random hopping phases, whereas its imaginary end-state eigenvalues yield a random imaginary gauge field. The boundary wave functions thus share a common random-walk envelope, while bulk states remain extended. The spectrum is real under open boundaries and on periodic rings with zero total imaginary gauge field, allowing boundary localization without spectral winding. An equivalent paired lattice realizes this mechanism through reciprocal hopping, balanced random gain and loss, and a fixed synthetic $\pi$ flux.
\end{abstract}

\maketitle
\begin{figure}[!t]
\includegraphics[width=\columnwidth]{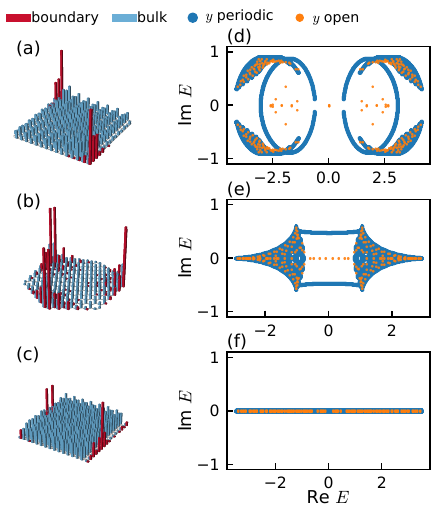}
\caption{Conventional and erratic hybrid skin-topological responses. (a),(d) Nonreciprocal lattice of Ref.~\cite{Lee2019}; (b),(e) Haldane lattice with gain and loss~\cite{Li2022GainLoss}; (c),(f) Eq.~\eqref{eq:H}. (a)--(c) Eigenstate-averaged site densities of boundary (red) and bulk (blue) states under fully open boundaries; separate height scales are used. (d)--(f) Complex spectra under fully open boundaries (orange) and spectral flow under $\mathrm{OBC}_x/\mathrm{PBC}_y$ as a phase $\theta$ is applied to the hopping that closes the periodic direction (blue).
The open geometry in (e) is a hexagonal flake; the spectrum in (f) remains real.}
\label{fig:contrast}
\end{figure}

\emph{Introduction}---Under open boundary conditions, nonreciprocal hopping can drive an extensive number of eigenstates to a boundary, giving rise to the non-Hermitian skin effect~\cite{Yao2018,Kunst2018,MartinezAlvarez2018,Lee2016,Leykam2017,Xiong2018,LeeThomale2019,Yokomizo2019,Gong2018,Kawabata2019PRX,Okuma2020,Zhang2020,Borgnia2020,Song2019,Li2020Critical,Yi2020,Longhi2019PRR,Longhi2020Unraveling,Longhi2022SelfHealing,Guo2021,Li2021ScaleFree}. The effect has been reviewed in Refs.~\cite{Bergholtz2021,Ashida2020,OkumaSato2023,Lin2023} and observed in several experimental platforms~\cite{Helbig2020,Hofmann2020,Weidemann2020,Xiao2020,Ghatak2020,ZhangL2021Acoustic,Wang2022Morphing,Liang2022}.
In two-dimensional hybrid skin-topological lattices~\cite{Lee2019,Li2020Switch,Li2022GainLoss,Zhu2022,Zou2021}, non-Hermiticity can affect topological boundary states~\cite{Hasan2010,Qi2011,Benalcazar2017} and bulk states differently. In the lattices of Fig.~\ref{fig:contrast}(a),(b), a periodic pattern of nonreciprocal hopping or balanced gain and loss suppresses bulk skin accumulation. The cancellation is incomplete for the topological boundary states, which accumulate at corners. This links topology in one direction to skin accumulation in the other. The periodic spectra in Fig.~\ref{fig:contrast}(d),(e) form the spectral loops associated with this accumulation~\cite{Kawabata2020HigherOrder,Okugawa2020,Fu2021,Palacios2021,Zhang2021Observation}.

Cancellation within each unit cell does not generally protect the bulk against random nonreciprocity. In the Hatano--Nelson chain~\cite{Hatano1996,Hatano1997}, nonreciprocity acts as an imaginary gauge field. Even when the local asymmetry has zero ensemble mean, its cumulative sum performs a random walk and localizes all eigenstates near the extrema of that walk~\cite{Longhi2025}. Eigenstates in a given sample can therefore peak at the same position, a feature that distinguishes erratic non-Hermitian skin localization from Anderson localization~\cite{Anderson1958}. This disorder-dependent localization has been observed in acoustic, phononic, and photonic systems~\cite{Zhong2026Obs,Phononic2026,Sun2026}.
The same difficulty occurs in two dimensions. Multiplying the nonreciprocal couplings of Ref.~\cite{Lee2019} by row-dependent random signs preserves their cancellation within every cell, yet bulk and boundary states localize together (Supplemental Material, Sec.~\ref{sm:exactnum}~\cite{SM}). Can erratic localization be confined to topological boundary states while the bulk remains extended?

Fig.~\ref{fig:contrast}(c) shows such a strip. The same random nonreciprocity acts throughout the lattice, yet only the topological boundary states localize. They peak at positions selected by the disorder along the two edges. The bulk remains extended and the spectrum stays real [Fig.~\ref{fig:contrast}(f)]. We call this response the erratic hybrid skin-topological effect.

\begin{figure}[!t]
\includegraphics[width=\columnwidth]{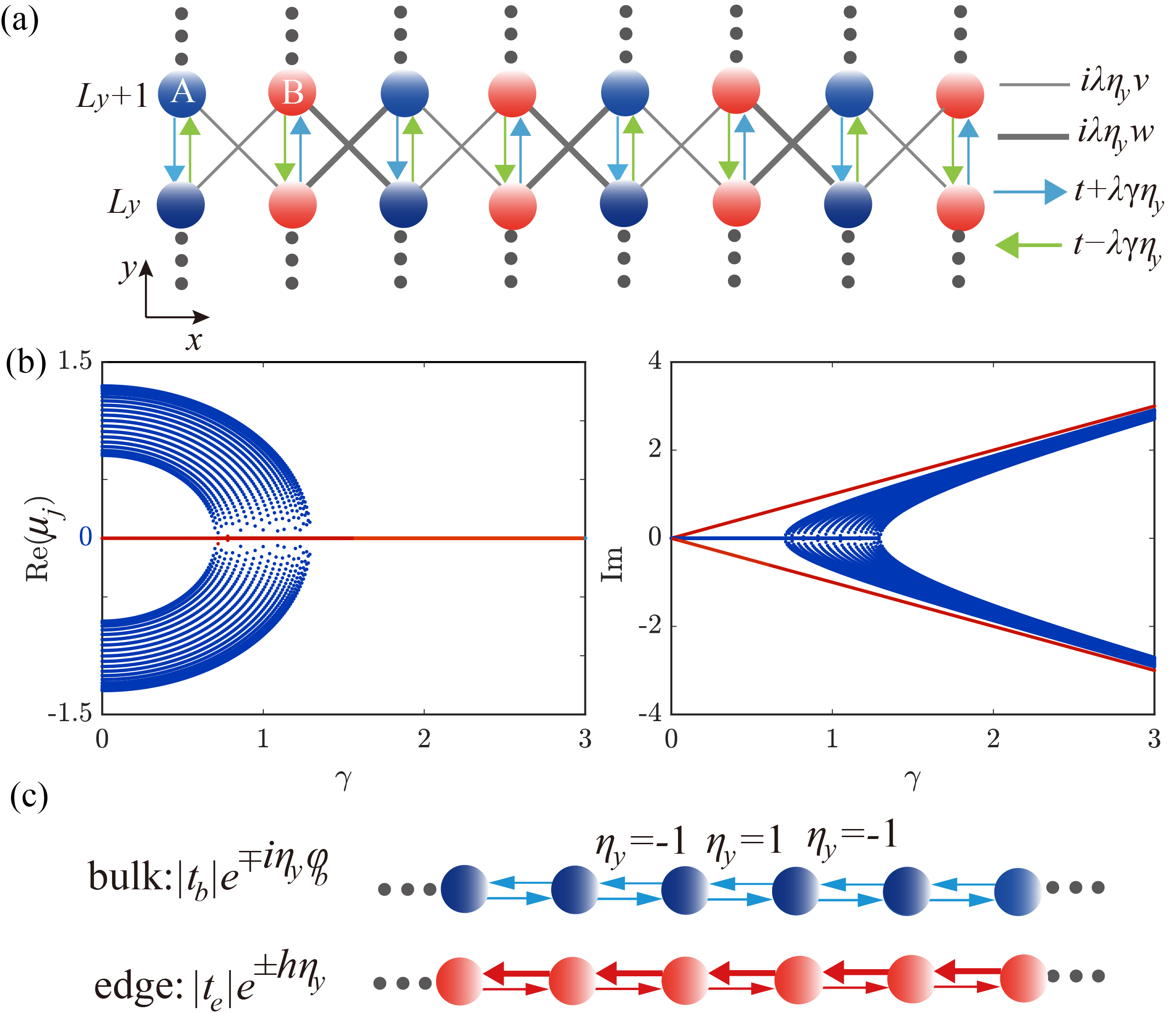}
\caption{Lattice, transverse spectrum, and effective one-dimensional chains. (a) Interrow hoppings in Eq.~\eqref{eq:H}. Blue and red sites denote A and B; thin and thick diagonal lines denote the terms proportional to $v$ and $w$, respectively. (b) Real and imaginary parts of the transverse eigenvalues $\mu_j$ of $M$ for $N_c=40$, $v=0.3$, and $w=1$. (c) The same random signs change only the hopping phases in the chain associated with a bulk mode, but change the two directional magnitudes in the chain associated with the left SSH end state. The right end state has the opposite asymmetry.}
\label{fig:model}
\end{figure}

\emph{Model}---Each of the $L_y$ rows contains $N_c$ cells $(A_x,B_x)$, with open boundaries along $x$ ($\mathrm{OBC}_x$). Let $\Hssh$ be the open Su--Schrieffer--Heeger (SSH) Hamiltonian with intracell hopping $v$ and intercell hopping $w$, where $w>v>0$~\cite{Su1979}, and let $\Gamma$ be its chiral operator, equal to $+1$ on A and $-1$ on B. The Hamiltonian is
\begin{align}
H&=\sum_{y=1}^{L_y-1}\big(
|y{+}1\rangle\langle y|\otimes T^R_y+
|y\rangle\langle y{+}1|\otimes T^L_y\big),\nonumber\\
T_y^{R,L}&=tI\mp i\lambda\eta_y M,\qquad
M=\Hssh+i\gamma\Gamma .
\label{eq:H}
\end{align}
Here $I$ is the identity and $t,\lambda,\gamma>0$. All hoppings between rows $y$ and $y+1$ share the sign $\eta_y=\pm1$. The signs are independent and equiprobable under open boundary conditions along $y$ ($\mathrm{OBC}_y$). Under periodic boundary conditions ($\mathrm{PBC}_y$), the coupling between rows $L_y$ and $1$ is added and the signs are chosen with $\sum_y\eta_y=0$. On sublattice A, the vertical hopping amplitudes along $+y$ and $-y$ are $t+\lambda\gamma\eta_y$ and $t-\lambda\gamma\eta_y$. The two amplitudes are exchanged on sublattice B, so the net vertical nonreciprocity cancels within each unit cell. The diagonal interrow hoppings are generated by $\Hssh$ and are Hermitian [Fig.~\ref{fig:model}(a)]. There is no hopping within a row.

The boundary bands can be traced to the uniform Hermitian limit, $\gamma=0$ and $\eta_y=+1$. The Bloch Hamiltonian along $y$ is $H(k_y)=2t\cos k_y\,I-2\lambda\sin k_y\,\Hssh$. The SSH spectrum is shifted and rescaled at each $k_y$, so every transverse eigenvector generates a band along $y$. The two SSH end states give nearly degenerate bands close to $2t\cos k_y$, with a splitting that is exponentially small in the strip width. At $k_y=0$ and $\pi$, the SSH term vanishes and the boundary and bulk eigenenergies coincide. Their transverse profiles nevertheless distinguish the boundary states from the bulk states at these crossings.

\emph{Exact mode decomposition}---Consider a transverse eigenmode $\bm v_j$ on one row, with $M\bm v_j=\mu_j\bm v_j$. Because all the interrow matrices in Eq.~\eqref{eq:H} are linear functions of $M$, hopping from row $y$ to either neighbor preserves $\bm v_j$ and multiplies its amplitude by a scalar:
\begin{equation}
T^{R,L}_y\bm v_j=t^{R,L}_{j,y}\bm v_j,\qquad
t^{R,L}_{j,y}=t\mp i\lambda\eta_y\mu_j .
\label{eq:tj}
\end{equation}
Let $u_j(y)$ be the longitudinal amplitude of this profile on row $y$, so that the full row vector is $\bm\psi_y=\sum_j\bm v_j u_j(y)$. Different transverse modes do not mix. Away from exceptional points of $M$, the profiles form a basis, and each coefficient obeys its own chain equation,
\begin{equation}
E u_j(y)=t^R_{j,y-1}u_j(y-1)+t^L_{j,y}u_j(y+1).
\label{eq:rowchain}
\end{equation}
Each mode defines an independent chain along $y$, with a fixed profile across $x$. Its eigenvalue $\mu_j$ determines the effective hoppings, not the energy $E$ of the full lattice. Solving Eq.~\eqref{eq:rowchain} gives $E$ and $u_j(y)$. The full spectrum is the union of these $2N_c$ chain spectra, with eigenstates $\psi(x,\sigma,y)=v_j(x,\sigma)u_j(y)$, where $\sigma=A,B$.

The two effective chains associated with the boundaries originate from the end states of the topological SSH chain. The anticommutation $\{\Gamma,\Hssh\}=0$ gives $M^2=\Hssh^2-\gamma^2I$, so an SSH pair at energies $\pm\varepsilon$ has $\mu=\pm\sqrt{\varepsilon^2-\gamma^2}$. Each pair becomes purely imaginary only when $\gamma$ exceeds its own $\varepsilon$. The pair of end states reaches this threshold first because its splitting is set by the small overlap between opposite ends. Let $\pm\delta$ be its energies at finite width and $\varepsilon_{\min}$ the smallest positive bulk energy. In the window $\delta<\gamma<\varepsilon_{\min}$, all bulk values $\mu_b$ are real, while the end states have $\mu_e=\pm i\gamma'$ with $\gamma'=\sqrt{\gamma^2-\delta^2}$ [Fig.~\ref{fig:model}(b)]. More generally, the parity-time ($\mathcal{PT}$) symmetry of $M$ constrains its eigenvalues to be real or to occur in complex-conjugate pairs~\cite{Bender1998,ElGanainy2018,Schomerus2013,Lieu2018,Weimann2017}.

For real $\mu_b$, the term $i\lambda\eta_y\mu_b$ in Eq.~\eqref{eq:tj} is imaginary. Flipping $\eta_y$ conjugates the hoppings and leaves their common modulus $|t_b|=\sqrt{t^2+\lambda^2\mu_b^2}$ unchanged for every $y$. Along an open chain, the phase accumulated between rows $y$ and $y+1$ can be absorbed into the amplitude on the next row. The resulting factor is $e^{-i\Phi_y}$, with $\Phi_y=\varphi_b\sum_{\ell<y}\eta_\ell$ and $\varphi_b=\arctan(\lambda\mu_b/t)$. Its modulus is one, so the bulk density is that of the uniform chain.

For $\mu_e=is\gamma'$ ($s=+1$ on the left and $-1$ on the right), the same term is real and the hoppings become $t\pm s\lambda\gamma'\eta_y$. Changing $\eta_y$ exchanges the stronger and weaker directions between rows $y$ and $y+1$. Their product is fixed, while their ratio fluctuates. For $0<\lambda\gamma'<t$, the hoppings are $t_e e^{\pm sh\eta_y}$, with $t_e=\sqrt{t^2-\lambda^2\gamma'^2}$ and $h=\operatorname{artanh}(\lambda\gamma'/t)$. Writing $u_e(y)=e^{sX_y}f(y)$ absorbs the ratio into the wave function, where $X_y=h\sum_{\ell<y}\eta_\ell$. Each step increases or decreases the envelope, so the density can peak near an interior extremum even when the total asymmetry is zero.

Fig.~\ref{fig:model}(c) contrasts the effective hoppings before these transformations. Both transformations yield uniform chains: since $X_{y+1}-X_y=h\eta_y$, substitution into Eq.~\eqref{eq:rowchain} leaves $t_e$ in both directions. The accumulated asymmetry remains in the right eigenstates. Under $\mathrm{OBC}_y$ the exact solutions are
\begin{align}
E_{b,m}&=2|t_b|\cos k_m,&
u_{b,m}(y)&\propto e^{-i\Phi_y}\sin(k_my),\label{eq:bulksol}\\
E_{e,m}&=2t_e\cos k_m,&
u_{e,m}(y)&\propto e^{sX_y}\sin(k_my),\label{eq:edgesol}
\end{align}
where $k_m=\pi m/(L_y+1)$ and $m=1,\ldots,L_y$. All eigenvalues are real. Under $\mathrm{OBC}_y$, the boundary-state row densities share the envelope $e^{2sX_y}$ but differ through the standing-wave factor. Under $\mathrm{PBC}_y$ with $\sum_y\eta_y=0$, the transformed states can be chosen as equal-modulus plane waves. Their energies remain real, and all states derived from the same SSH end state have the same normalized row density (SM, Sec.~\ref{sm:exact}).

\begin{figure}[!t]
\includegraphics[width=\columnwidth]{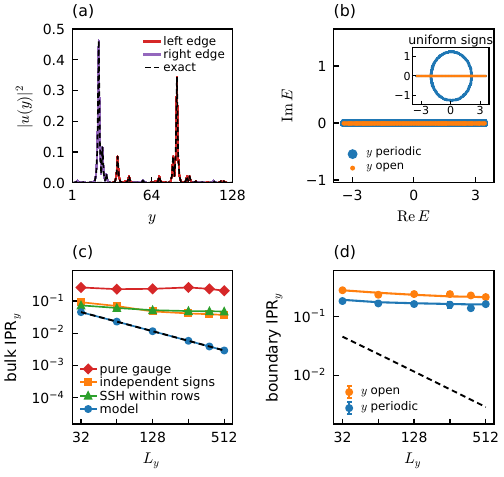}
\caption{Selective localization and spectral response under $\mathrm{OBC}_x$. Parameters are $N_c=5$, $v=0.3$, $w=t=1$, $\gamma=0.5$, and $\lambda=1.2$.
(a) Normalized row densities at $L_y=128$ under $\mathrm{PBC}_y$ with boundary phase $\theta=\pi/2$. Red and purple denote boundary states derived from the left and right SSH end states. The dashed curves are the exact probability densities.
(b) Complex-energy spectrum for the disorder realization in (a), with uniform signs ($L_y=32$) in the inset. Orange denotes $\mathrm{OBC}_y$; blue shows the spectral flow under $\mathrm{PBC}_y$ as $\theta$ is varied.
(c) Bulk-state inverse participation ratio (IPR) under $\mathrm{OBC}_y$ for Eq.~\eqref{eq:H} and three modified lattices.
(d) Boundary-state IPR. Symbols give disorder-averaged means with standard errors from diagonalization; solid curves are averages from exact eigenfunctions. The dashed curves in (c),(d) give the standing-wave value.}
\label{fig:quant}
\end{figure}

We verify the analytic solution by diagonalizing the full Hamiltonian. Boundary states are selected by their projection onto the invariant subspace spanned by the two SSH end states. Biorthogonal projection with the left eigenvectors of $M$ separates the components associated with the two end states even when their energies are degenerate (SM, Secs.~\ref{sm:exact} and \ref{sm:exactnum}). Fig.~\ref{fig:quant}(a) compares the resulting normalized row densities under $\mathrm{PBC}_y$ with the exact probability densities. The densities of states derived from the left end state coincide and peak near the maximum of $X_y$; those derived from the right end state peak near its minimum.

\emph{Localization without spectral winding}---With uniform signs, the effective chain associated with an SSH end state has $E_e(k)=2t\cos k-2is\lambda\gamma'\sin k$. The spectra associated with the left and right end states trace the same ellipse in opposite directions [inset of Fig.~\ref{fig:quant}(b)]~\cite{Okuma2020,Zhang2020,Borgnia2020}, with winding numbers $-1$ and $+1$. The spectral winding of the full Hamiltonian is meaningful only about a reference energy that lies in a point gap of the spectrum for every transverse mode; where such a common point gap exists, the two boundary contributions cancel.

With $\sum_y\eta_y=0$, the nonunitary rescaling $e^{sX_y}$ is single valued around the ring. Each effective chain is equivalent to a Hermitian chain for every $\theta$, so its spectrum is real and its winding number vanishes [Fig.~\ref{fig:quant}(b)]. The spectrum depends on the net imaginary gauge flux around the ring, whereas the extrema of $X_y$ set the localization centers [Fig.~\ref{fig:quant}(a)]. With unconditioned independent signs, a nonzero sum produces a narrow spectral ellipse for each SSH end state, with a typical imaginary width $O(L_y^{-1/2})$ and nonzero winding about reference energies inside the ellipse (SM, Sec.~\ref{sm:exact}).

Localization along $y$ is quantified by $\ipr_y=\sum_y p(y)^2$. For a normalized right eigenstate, the row probability is $p(y)=\sum_{x,\sigma}|\psi(x,\sigma,y)|^2$. Summing over a row factors out the transverse localization of a boundary state and tests whether it spreads along the edge. For an extended state, $\ipr_y$ scales as $1/L_y$. The resolved bulk modes retain the standing-wave value $3/[2(L_y+1)]$ up to $L_y=512$ [Fig.~\ref{fig:quant}(c)]. The disorder-averaged boundary-state IPR agrees with the exact result and levels off over the sizes studied under both boundary conditions [Fig.~\ref{fig:quant}(d)]~\cite{Longhi2025,Schehr2012}. Under $\mathrm{OBC}_y$, the standing-wave factor differentiates the individual row densities, but the probability remains concentrated near the extrema of $sX_y$.

\emph{General mechanism and modified lattices}---Consider a strip that decomposes into independent sectors labeled by its transverse modes. Selective localization occurs when disorder enters the effective bulk chains only through hopping phases, but produces a random directional ratio at fixed hopping product in the effective chains associated with the SSH end states. Let $t^R_{j,y}$ and $t^L_{j,y}$ be the hoppings of the chain labeled by $j$ between rows $y$ and $y+1$. The two responses follow from
\begin{align}
t^{R,L}_{b,y}=|t_b| e^{\mp i\varphi_{b,y}}, \qquad
t^{R,L}_{e,y}=t_e e^{\pm h_y},\qquad \langle h_y\rangle=0,
\label{eq:criterion}
\end{align}
where $|t_b|$ and $t_e$ are positive constants and there are no random on-site terms. The bulk phases $\varphi_{b,y}$ can be gauged into the boundary condition without changing the density. Independent, identically distributed $h_y$ with zero mean and nonzero finite variance give the corresponding boundary states an envelope set by a random walk. On a finite ring, exact equivalence to a Hermitian chain for every $\theta$ requires $\sum_y h_y=0$ in that realization. The condition $\langle h_y\rangle=0$ refers only to the disorder ensemble.

This dependence on the transverse mode is absent in a similarity transformation of a Hermitian reference Hamiltonian $H_0$ by a pure gauge field,
\begin{equation}
H=SH_0S^{-1},\qquad S_{ii}=e^{\chi_{y(i)}},
\label{eq:puregauge}
\end{equation}
where $\chi_y$ is a real row-dependent random field. Choosing $\chi_y$ to be a random walk places the same envelope on the boundary and bulk states, and both can localize [Fig.~\ref{fig:quant}(c)]. Two other modifications break the common transverse eigenbasis. In one, the signs are drawn independently in each cell. In the other, the diagonal interrow hoppings are replaced by SSH hopping within each row. Both retain unit-cell cancellation but depart from the standing-wave bulk scaling over the sizes studied. Exact separation can be retained with disorder on the edge sites if the couplings share the same transverse operator. A distinct model, made of weakly coupled SSH rows with edge-site disorder, shows the same selective boundary localization over the sizes studied when residual mode mixing is small (SM, Secs.~\ref{sm:exactnum} and \ref{sm:edge}).

\begin{figure}[!t]
\includegraphics[width=\columnwidth]{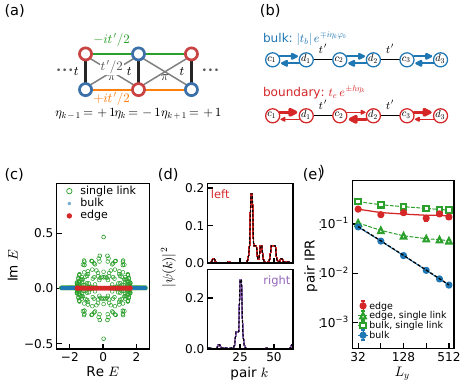}
\caption{Reciprocal realization of Eq.~\eqref{eq:GLs} with gain and loss under $\mathrm{OBC}_x$.
(a) Three representative row pairs in an A-sublattice column; the ellipses denote omitted pairs. Red and blue denote gain and loss, with the assignment reversed on B. The hopping $t$ couples the two rows within each pair, and the four hoppings between neighboring pairs enclose a synthetic flux $\pi$.
(b) Effective chains associated with a bulk transverse mode (blue) and the left SSH end state (red) in the $c_k,d_k$ basis.
(c) Complex-energy spectra at $L_y=128$ under $\mathrm{OBC}_y$, with synthetic $\pi$ flux (bulk blue, boundary red) and with a single interpair hopping (green).
(d) Left- and right-boundary pair densities under $\mathrm{PBC}_y$, with $\theta=\pi/2$ applied to the hopping that closes the periodic direction. Each density is summed over the two rows of a pair. Dashed curves are the exact probability densities.
(e) Pair IPR under $\mathrm{OBC}_y$. Red circles and line show the boundary data and exact result for Eq.~\eqref{eq:GLs}. Blue circles show its bulk data. Green triangles and open squares show the boundary and bulk data when only one interpair hopping is retained. The dashed line scales as $1/L_y$.}
\label{fig:gl}
\end{figure}

\emph{Reciprocal realization with gain and loss}---The same mechanism can be realized with on-site gain and loss~\cite{Longhi2025,ElGanainy2018,Ruter2010,Regensburger2012}. Rows $2k-1$ and $2k$ form pair $k$. The nonreciprocal couplings of Eq.~\eqref{eq:H} act within each pair, while adjacent pairs are connected by a reciprocal hopping $t'$. A unitary rotation within each pair gives (SM, Sec.~\ref{sm:gl})
\begin{align}
H_{\mathrm{GL}}={}&
\sum_k |k\rangle\langle k|\otimes
\big(t\sigma_x-\lambda\eta_k\sigma_z M\big)\nonumber\\
&+\sum_k\big(|k{+}1\rangle\langle k|\otimes C+\mathrm{h.c.}\big),
\label{eq:GLs}
\end{align}
where $\sigma_x,\sigma_z$ act on the two rows and $\sigma_z=+1$ on row $2k-1$. The term $t\sigma_x$ couples the two rows of each pair. Within each row, the real SSH hoppings $-\lambda\eta_k\sigma_z\Hssh$ and the on-site term $-i\lambda\gamma\eta_k\sigma_z\Gamma$ change sign together. For $\eta_k=+1$, an A-sublattice site has loss on the odd row and gain on the even row, with the reverse assignment on B. The interpair matrix $C=(t'/2)(i\sigma_z+\sigma_x)$ acts at fixed transverse site. Its entries give the hoppings from pair $k$ to $k+1$, with complex-conjugate reverse hoppings. Each interpair plaquette encloses a synthetic flux $\pi$ [Fig.~\ref{fig:gl}(a)].

The rotation acts within each pair, so it preserves the spectrum and the density summed over the two rows. In the rotated row basis $c_k,d_k$ of Fig.~\ref{fig:gl}(b), $t'$ connects $d_k$ to $c_{k+1}$. The random signs now appear only in the two directional hoppings between $c_k$ and $d_k$. They generate a phase for a bulk transverse mode and a fluctuating hopping ratio for an SSH end state. Choosing $t'=t_e$ makes the rescaled boundary chain uniform. The spectrum is real under $\mathrm{OBC}_y$ and under $\mathrm{PBC}_y$ with $\sum_k\eta_k=0$; the periodic pair densities agree with the exact solution. As the length increases, the bulk pair IPR decreases as $1/L_y$ and the boundary pair IPR levels off [Fig.~\ref{fig:gl}(c)--(e)].

Replacing the four interpair hoppings by one reciprocal hopping changes the bulk IPR scaling and produces complex boundary-state eigenvalues [Fig.~\ref{fig:gl}(c),(e)]. The boundary IPR decreases over the sizes studied. Making all four amplitudes real at fixed magnitude gives a different result: the bulk and boundary pair densities are extended, and part of the boundary-state spectrum is complex (SM, Sec.~\ref{sm:gl}).

Chiral edge states also respond to gain and loss~\cite{Liu2024Chiral}. A common transverse basis independent of $k_y$ in the clean two-dimensional parent would force its isolated bands to have zero Chern number. In finite Haldane strips with zigzag edges, random gain and loss produce probability distributions governed by a random walk for the in-gap chiral edge states. The observed bulk scaling depends on how the strip width grows with its length (SM, Sec.~\ref{sm:haldane}).

\emph{Conclusion}---Random nonreciprocity can localize topological boundary states while leaving the bulk extended, even when their energy ranges overlap. A common transverse operator makes this separation exact: its real bulk eigenvalues give removable hopping phases, whereas its imaginary eigenvalues associated with SSH end states change the wave-function amplitudes. The spectrum remains real under open boundaries and on periodic rings with zero total imaginary gauge field. The boundary states nevertheless localize near the extrema of a random walk without spectral winding. This distinguishes localization caused by fluctuations of the nonreciprocity from accumulation driven by its net value. The paired model provides a reciprocal realization with balanced random gain and loss, synchronously varying SSH hoppings, and a fixed synthetic $\pi$ flux. The required couplings can be engineered in circuits, photonic lattices, dissipative cold-atom systems, or through reservoir engineering~\cite{Helbig2020,Zou2021,Weidemann2020,Regensburger2012,Liang2022,Metelmann2015}.


\emph{Acknowledgments}---This work was supported by the National Natural Science Foundation of China (Grant No. ZK20260179).

\emph{Data availability}---The data that support the findings of this Letter are available from the
authors upon reasonable request.

\bibliography{refs_v11}

\clearpage
\onecolumngrid
\setlength{\abovedisplayskip}{8pt plus 2pt minus 2pt}
\setlength{\belowdisplayskip}{8pt plus 2pt minus 2pt}
\setcounter{equation}{0}\setcounter{figure}{0}\setcounter{table}{0}\setcounter{section}{0}
\renewcommand{\theequation}{S\arabic{equation}}
\renewcommand{\thefigure}{S\arabic{figure}}
\renewcommand{\thetable}{S\arabic{table}}
\renewcommand{\theHfigure}{S\arabic{figure}}
\renewcommand{\theHequation}{S\arabic{equation}}
\renewcommand{\theHtable}{S\arabic{table}}
\setcounter{secnumdepth}{2}
\renewcommand{\thesection}{S\Roman{section}}
\renewcommand{\thesubsection}{\Alph{subsection}}
\setcounter{topnumber}{3}\setcounter{totalnumber}{4}
\renewcommand{\topfraction}{0.92}
\renewcommand{\textfraction}{0.05}
\renewcommand{\floatpagefraction}{0.82}

\begin{center}
\textbf{Supplemental Material for ``Erratic hybrid skin-topological effect''}
\end{center}

\vspace{2mm}
This Supplemental Material provides the derivations and numerical details supporting the main text. The main model and its paired realization with gain and loss are exact. The SSH model with nonreciprocity restricted to edge sites and the finite Haldane strip are numerical extensions at finite size. Section~\ref{sm:exact} derives the exact mode decomposition, wave functions, and spectral winding. Section~\ref{sm:exactnum} verifies the solution by full diagonalization and examines modified lattices. Section~\ref{sm:gl} derives the reciprocal realization with gain and loss. Sections~\ref{sm:edge} and \ref{sm:haldane} study the two extensions. Equations and figures without the prefix S refer to the main text.

\section{Exact mode decomposition and spectral winding}
\label{sm:exact}

\subsection{Independent transverse modes}

All interrow couplings in Eq.~(1) are linear functions of the same transverse operator $M=\Hssh+i\gamma\Gamma$. The diagonal hoppings in Fig.~2(a) are Hermitian; the non-Hermiticity resides only in the vertical hoppings. Indeed,
\begin{equation}
H-H^\dagger=2\lambda\gamma\sum_y\eta_y
\bigl(|y{+}1\rangle\langle y|-|y\rangle\langle y{+}1|\bigr)\otimes\Gamma .
\label{S:nonherm}
\end{equation}
There is no gain or loss in this model. The right and left eigenvectors of the common transverse operator $M$ obey
\begin{equation}
M\bm v_j=\mu_j\bm v_j,
\qquad
\bm w_j^\dagger M=\mu_j\bm w_j^\dagger,
\qquad
\bm w_j^\dagger\bm v_l=\delta_{jl}.
\label{S:biorth}
\end{equation}
Away from exceptional points they form a complete basis. Expanding the row vector as $\bm\psi_y=\sum_j\bm v_j u_j(y)$ and projecting with $\bm w_j^\dagger$ gives
\begin{equation}
E u_j(y)=t^R_{j,y-1}u_j(y-1)+t^L_{j,y}u_j(y+1),
\qquad
t^{R,L}_{j,y}=t\mp i\lambda\eta_y\mu_j .
\label{S:chain}
\end{equation}
Thus the two-dimensional Hamiltonian separates into $2N_c$ independent one-dimensional chains, one for each transverse eigenmode $\bm v_j$. The function $u_j(y)$ gives the longitudinal amplitude of that mode. The product states $v_j(x,\sigma)u_j(y)$ account for all $2N_cL_y$ degrees of freedom. For each product state, the normalized row density is determined by $|u_j(y)|^2$: the transverse mode fixes the profile across the strip, while $u_j(y)$ fixes the envelope along it. This decomposition remains valid when the spectra of different transverse modes overlap.

Chiral symmetry pairs the SSH eigenstates at energies $\pm\varepsilon$. In this pair subspace,
\begin{equation}
M=\begin{pmatrix}\varepsilon&i\gamma\\ i\gamma&-\varepsilon\end{pmatrix},
\qquad
\mu=\pm\sqrt{\varepsilon^2-\gamma^2}.
\label{S:Mpair}
\end{equation}
For the two finite-width end states, let $\pm\delta$ be their small energies. In the basis of left- and right-localized combinations,
\begin{equation}
M=\begin{pmatrix}i\gamma&\delta\\ \delta&-i\gamma\end{pmatrix},
\qquad
\mu_e=\pm i\sqrt{\gamma^2-\delta^2}\equiv\pm i\gamma'.
\label{S:Mend}
\end{equation}
To leading order,
\begin{equation}
\delta\simeq w\left(1-\frac{v^2}{w^2}\right)\left(\frac vw\right)^{N_c}.
\label{S:delta}
\end{equation}
The mirror reflection that exchanges $A_x$ with $B_{N_c+1-x}$ reverses $\Gamma$ and leaves $\Hssh$ invariant. Combined with complex conjugation, it gives $(\mathcal{PT})M(\mathcal{PT})^{-1}=M$. Hence the eigenvalues of $M$ are real or form complex-conjugate pairs. If $\varepsilon_{\min}$ is the smallest positive bulk energy of the SSH chain, then
\begin{equation}
\delta<\gamma<\varepsilon_{\min}
\label{S:window}
\end{equation}
places only the end-state pair in the $\mathcal{PT}$-broken sector. All bulk $\mu_b$ are real, while the two end-state eigenvalues are $\pm i\gamma'$.
For the parameters used in Fig.~3, $\gamma=0.5$ lies inside this window and $\lambda\gamma'<t$.

\subsection{Bulk and edge-mode solutions}

For a real bulk eigenvalue $\mu_b$,
\begin{equation}
t^R_{b,y}=|t_b|e^{-i\eta_y\varphi_b},
\qquad
t^L_{b,y}=\bigl(t^R_{b,y}\bigr)^*,
\qquad
|t_b|=\sqrt{t^2+\lambda^2\mu_b^2},
\label{S:tb}
\end{equation}
where $\varphi_b=\arctan(\lambda\mu_b/t)$. The unitary transformation
\begin{equation}
u_b(y)=e^{-i\Phi_y}f(y),
\qquad
\Phi_y=\varphi_b\sum_{\ell<y}\eta_\ell,
\label{S:gauge}
\end{equation}
removes these phases without changing the right-eigenstate density.

\begin{figure}[!t]
\centering
\includegraphics[width=0.96\textwidth]{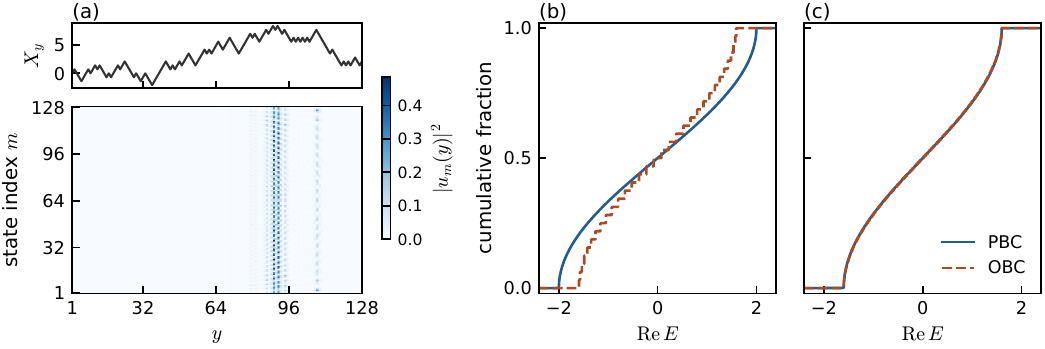}
\caption{(a) Random walk and row densities of the 128 states derived from the left SSH end state under $\mathrm{OBC}_y$, ordered by energy. (b),(c) Cumulative distributions of the real parts of the boundary-state eigenenergies under $\mathrm{OBC}_y$ and $\mathrm{PBC}_y$. Panel (b) uses uniform signs at $L_y=32$ and (c) uses random signs constrained by $\sum_y\eta_y=0$ at $L_y=128$.}
\label{fig:Sobc}
\end{figure}

In the real-spectrum region $a_e\equiv\lambda\gamma'<t$, a boundary eigenvalue $\mu_e=is\gamma'$ with $s=+1$ on the left and $s=-1$ on the right gives
\begin{equation}
t^{R,L}_{e,y}=t\pm s\lambda\gamma'\eta_y
=t_e e^{\pm s h\eta_y},
\quad
t_e=\sqrt{t^2-\lambda^2\gamma'^2},
\quad
h=\operatorname{artanh}\frac{\lambda\gamma'}t.
\label{S:te}
\end{equation}
Here the product of the two hoppings is fixed, but their ratio is random. The nonunitary rescaling
\begin{equation}
u_e(y)=e^{sX_y}f(y),
\qquad
X_y=h\sum_{\ell<y}\eta_\ell,
\label{S:sim}
\end{equation}
maps the corresponding effective chain to a uniform chain. Under $\mathrm{OBC}_y$ the exact solutions are
\begin{align}
E_{b,m}&=2|t_b|\cos k_m,
&u_{b,m}(y)&=\sqrt{\frac{2}{L_y+1}}e^{-i\Phi_y}\sin(k_my),\nonumber\\
E_{e,m}&=2t_e\cos k_m,
&u_{e,m}(y)&\propto e^{sX_y}\sin(k_my),
\qquad k_m=\frac{\pi m}{L_y+1}.
\label{S:obcsol}
\end{align}
The bulk density is exactly that of an extended standing wave. Boundary states derived from the same SSH end state share one random envelope and differ only through their standing-wave nodes. Fig.~\ref{fig:Sobc} displays all states derived from the left end state for one realization.

Under $\mathrm{PBC}_y$ with $\sum_y\eta_y=0$, the rescaling is single valued. We multiply the hopping from row $1$ to row $L_y$ by $e^{i\theta}$ and the reverse hopping by $e^{-i\theta}$. The uniform chain then obeys $f(y+L_y)=e^{i\theta}f(y)$. Then
\begin{equation}
E_{e,m}=2t_e\cos k_m,
\qquad
|u_{e,m}(y)|^2=\frac{e^{2sX_y}}{\sum_{y'}e^{2sX_{y'}}},
\qquad
k_m=\frac{2\pi m+\theta}{L_y}.
\label{S:edgepbc}
\end{equation}
Every traveling-wave state derived from the same SSH end state therefore has the same normalized density. A nonzero $\theta$ is used in density plots to remove the accidental $k\leftrightarrow-k$ degeneracy.

\subsection{Inverse participation ratio, winding, and limiting cases}

For a normalized row density $p(y)$, we use
\begin{equation}
\ipr_y=\sum_y p(y)^2.
\label{S:ipr1}
\end{equation}
The bulk states have
\begin{equation}
\ipr_y^{\mathrm{bulk}}=\frac{3}{2(L_y+1)}
\label{S:iprstanding}
\end{equation}
for the even sizes used here. The boundary-state values follow directly from Eqs.~\eqref{S:obcsol} and \eqref{S:edgepbc}:
\begin{equation}
\ipr_{e,m}^{\mathrm{OBC}}
=\frac{\sum_y e^{4sX_y}\sin^4(k_my)}{\left[\sum_y e^{2sX_y}\sin^2(k_my)\right]^2},
\qquad
\ipr_e^{\mathrm{PBC}}
=\frac{\sum_y e^{4sX_y}}{\left(\sum_y e^{2sX_y}\right)^2}.
\label{S:ipredge}
\end{equation}
The large values of $sX_y$ dominate both expressions, so their disorder averages level off rather than scale as $1/L_y$. The exact curves in Fig.~3(d) average Eq.~\eqref{S:ipredge} over 2000 walks per size.

For uniform signs, the effective chain associated with transverse mode $j$ has
\begin{equation}
E_j(k)=2t\cos k-2\lambda\mu_j\sin k.
\label{S:Ek}
\end{equation}
The spectra associated with bulk transverse modes are real and do not wind. The spectra associated with the two SSH end states trace the same ellipse in opposite directions and have winding numbers $-1$ and $+1$ about the origin. The spectral winding of the full Hamiltonian about a reference energy is meaningful only if that energy lies in a point gap of the spectrum for every transverse mode; where such a common point gap exists, the two boundary contributions cancel. For the constrained random signs used in the main text, Eqs.~\eqref{S:gauge} and \eqref{S:sim} are single valued on the ring. Every effective chain is equivalent to a Hermitian uniform chain for every $\theta$, so its spectrum is real and its winding number vanishes. The spectra under $\mathrm{OBC}_y$ and $\mathrm{PBC}_y$ approach the same real band in the large-size limit [Fig.~\ref{fig:Sobc}(b),(c)]. Localization persists because it is controlled by fluctuations of the partial sums $X_y$, not by a nonzero terminal value of the walk.

For unconditioned independent signs, the disorder still has zero ensemble mean, but a finite ring has a residual net field. Let $S_L=\sum_y\eta_y$. Applying a phase $\theta$ to the hopping that closes the ring, Eq.~\eqref{S:sim} gives
\begin{equation}
k_m=\frac{2\pi m+\theta}{L_y}+i\frac{s hS_L}{L_y},
\qquad
E_m=2t_e\cos k_m.
\label{S:unbalanced}
\end{equation}
Typically $S_L=O(\sqrt{L_y})$, so the imaginary spectral width is $O(L_y^{-1/2})$. The density follows the walk after its linear drift, $h(y-1)S_L/L_y$, is subtracted. At any finite size with $S_L\neq0$, varying $\theta$ traces a narrow ellipse, and the winding number of the spectrum associated with an SSH end state remains $\pm1$ about reference energies inside it. In the large-size limit, the ellipse collapses and its point gap closes; the integer winding does not continuously decrease to zero. We impose $S_L=0$ in the main calculations to remove this finite-size net field exactly.

The exact solution identifies the limits of the selective real-spectrum regime. For $\gamma<\delta$, every $\mu_j$ is real and all effective chains carry only hopping phases. As $\gamma$ crosses a positive bulk energy $\varepsilon_b$, the corresponding pair acquires purely imaginary $\mu_b$. Its hopping product remains independent of $y$, while the directional ratio becomes random. At $\gamma=\varepsilon_b$, $M$ has an exceptional point and the ordinary eigenvector basis must be replaced by a Jordan chain. Within the window in Eq.~\eqref{S:window}, the main text uses $a_e<t$. At $a_e=t$, one directional hopping in each chain associated with an SSH end state vanishes and the spectrum under $\mathrm{OBC}_y$ collapses to zero. For $a_e>t$,
\begin{equation}
E_{e,m}=2i\sqrt{a_e^2-t^2}\cos\frac{\pi m}{L_y+1},
\label{S:imagbranch}
\end{equation}
so the boundary spectrum lies on the imaginary axis while the bulk can remain real and extended.

\FloatBarrier
\section{Numerical diagonalization and tests of mode separation}
\label{sm:exactnum}

\subsection{Numerical protocol}

All numerical points are obtained by direct diagonalization of the stated Hamiltonians. Unless noted otherwise, the plotted densities and IPRs are calculated from normalized right eigenvectors. For Eq.~(1), a state is classified as a boundary state when the squared norm of its projection onto the invariant subspace of the two SSH end states exceeds one half. Projection with the left eigenvectors $\bm w_j$ separates the two end-state components. For the IPR of an eigenstate of the full Hamiltonian, $p(y)$ is the normalized sum of its right-eigenstate density on row $y$. At large $L_y$, the non-normality scale
\begin{equation}
\Lambda=\exp(X_{\max}-X_{\min}),
\label{S:kappa}
\end{equation}
can become large. Strongly non-normal boundary subspaces are rediagonalized at higher precision. For the pure gauge comparison in Fig.~3(c), samples that fail the precision check are computed by diagonalizing the exact one-dimensional blocks at higher precision. The analytical curves are identified separately in the captions.

\emph{Numerical parameters.} Fig.~3 uses $N_c=5$, $v=0.3$, $w=t=1$, $\gamma=0.5$, and $\lambda=1.2$. For $L_y=(32,64,128,256,384,512)$, each boundary condition uses $(40,40,24,12,48,48)$ disorder realizations; the exact boundary curves average 2000 random walks per size. At the same lengths, the pure gauge, independent cell sign, and model without diagonal interrow hopping in Fig.~3(c) use $(40,40,24,12,48,48)$, $(20,20,10,6,4,4)$, and $(20,20,10,4,4,4)$ realizations, respectively. Fig.~4(e) averages 24 realizations per size. Parameters and sample counts for the remaining tests are stated in their captions or below.

\subsection{What protects the bulk?}

The following tests distinguish exact mode separation from local cancellation. First, the diagonal interrow hoppings of Eq.~(1) are removed and $\Hssh$ is placed within each row. The remaining vertical nonreciprocity still cancels between A and B in every cell, but the row Hamiltonian and interrow coupling no longer share one eigenbasis. Modes of opposite SSH energy mix, and the bulk IPR departs from standing-wave scaling [Fig.~3(c)].

\begin{figure}[!t]
\centering
\includegraphics[width=0.97\textwidth]{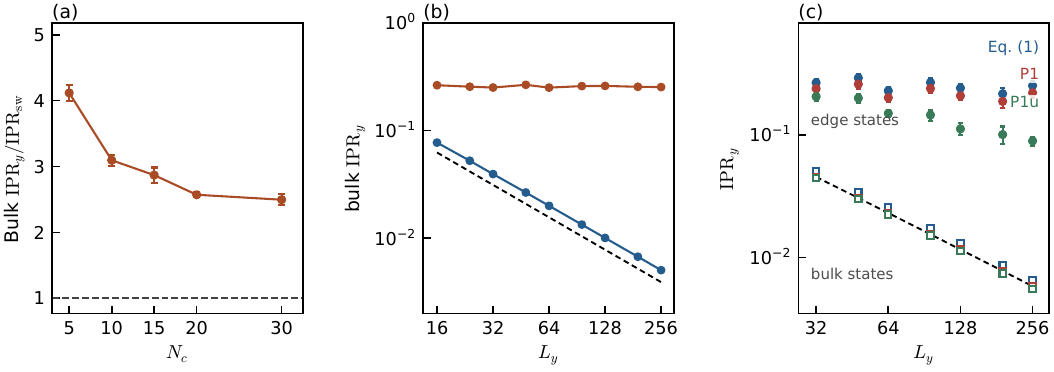}
\caption{(a) Mean bulk IPR relative to $\ipr_{\rm sw}=3/[2(L_y+1)]$ as the width $N_c$ varies at fixed $L_y=128$. Brown points use independent cell signs; the dashed line is the exact mode-separated result. The numbers of disorder realizations are $10,6,4,6,3$ at $N_c=5,10,15,20,30$, respectively. (b) Bulk IPR versus length in the lattice of Ref.~\cite{Lee2019}, using $L_x=5$, $\mathrm{OBC}_x/\mathrm{PBC}_y$, and the hoppings of Fig.~1(a). Blue and brown denote uniform and random row signs. Random-sign points average 16 realizations; the dashed line scales as $1/L_y$. (c) Boundary-state (circles) and bulk-state (squares) IPR for Eq.~(1), P1, and P1u, averaged over 24 realizations per point. The dashed line is the standing-wave result. Error bars are standard errors.}
\label{fig:Scontrols}
\end{figure}

Independent signs in every cell break the same structure. With
\begin{equation}
D_y=\operatorname{diag}(\eta_{1,y},\eta_{1,y},\ldots,\eta_{N_c,y},\eta_{N_c,y}),
\qquad
T_y^{R,L}=tI\mp\frac{i\lambda}{2}(D_yM+MD_y),
\label{S:percell}
\end{equation}
the interrow matrices generally lack a common transverse eigenbasis. Fig.~\ref{fig:Scontrols}(a) varies the width $N_c$ at fixed $L_y=128$. The bulk IPR from the right eigenvectors decreases as the strip widens, but remains above the standing-wave reference $\ipr_{\rm sw}=3/[2(L_y+1)]$. For Eq.~(1), the reference is evaluated separately for each transverse mode because numerical eigenvectors can mix modes within a degenerate bulk subspace.

The conventional hybrid skin-topological lattice of Ref.~\cite{Lee2019} provides a separate test. Multiplying all nonreciprocal couplings in row $y$ by one sign $\eta_y$ preserves cancellation within every cell, while the departure of the bulk IPR from $1/L_y$ scaling over $L_y=16$--256 indicates localization generated by row-dependent mode mixing [Fig.~\ref{fig:Scontrols}(b)].

Exact separation can instead be retained when the non-Hermiticity is restricted to the two edge sites. Replacing $M$ by $M_P=\Hssh+i\gamma P\Gamma$, where $P$ projects onto $A_1$ and $B_{N_c}$, gives model P1. Its bulk states remain extended and its boundary states localize. The comparison model P1u uses $T^{R,L}_{y,\mathrm{P1u}}=tI\mp i\lambda\Hssh\pm\lambda\gamma\eta_yP\Gamma$, so only the edge term carries the random sign. The end-state subspace is then no longer invariant and the boundary IPR decreases with size [Fig.~\ref{fig:Scontrols}(c)]. Both models use the parameters of Fig.~3. This comparison isolates the common-operator condition from restricting non-Hermiticity to the edges.

A similarity transformation by a pure gauge field acts uniformly on every transverse mode. If $H_0$ is Hermitian and
\begin{equation}
H=SH_0S^{-1},
\qquad
S=\operatorname{diag}(e^{\chi_i}),
\label{S:puregauge}
\end{equation}
then every eigenvector of $H_0$ is multiplied by $e^{\chi_i}$. Choosing $\chi_i=X_y$ for every site in row $y$ places the same random-walk envelope on every transverse mode, so boundary and bulk states localize together [Fig.~3(c)].

Fig.~1(a),(d) uses the lattice of Ref.~\cite{Lee2019} with $8\times8$ cells, $t_x=t_y=1$, $t'=2$, and $(\delta_1,\delta_2,\delta_3,\delta_4)=(0.4,0.4,-0.8,-0.8)$. A state is classified as a boundary state when at least 0.8 of its total probability lies on the outer ring. Fig.~1(b) and the spectrum under fully open boundary conditions in (e) use the 216-site hexagonal Haldane flake of Ref.~\cite{Li2022GainLoss}, with $t_1=1$, $t_2=0.2$, $\phi=\pi/2$, $m=0$, and $\gamma=0.6$. The eight states in the bulk gap are classified as boundary states. The spectral flow in (e) is calculated for a zigzag strip of 12 columns and 24 rows using the same parameters and 64 values of $\theta$.

Fig.~1(c),(f) uses Eq.~(1) with $N_c=8$ and $L_y=16$. The illustrated realization was selected by requiring both extrema of the walk to lie in the middle half of the strip. The open sample uses the signs of this walk and the closing sign is chosen to balance the periodic sample. In panels (a)--(c), the red and blue profiles are scaled to peak heights 1 and 0.35, respectively.

\section{Reciprocal realization with gain and loss}
\label{sm:gl}

\subsection{Unitary mapping}

The paired form of the nonreciprocal model is unitarily equivalent to Eq.~(8). Rows $2k-1$ and $2k$ form pair $k$. The couplings $t\mp i\lambda\eta_kM$ act within pair $k$, and row $2k$ is coupled to row $2k+1$ by the reciprocal hopping $t'$. With Pauli matrices $\sigma$ acting on the two rows,
\begin{equation}
H_k=t\sigma_x\otimes I-\lambda\eta_k\sigma_y\otimes M,
\qquad
B=t'|1\rangle\langle2|\otimes I.
\label{S:pairblocks}
\end{equation}
The fixed rotation $U=e^{-i\pi\sigma_x/4}$ gives
\begin{equation}
U\sigma_yU^\dagger=\sigma_z,
\qquad
UBU^\dagger=\frac{t'}2
\begin{pmatrix}i&1\\1&-i\end{pmatrix},
\label{S:Urules}
\end{equation}
and hence the Hamiltonian with gain and loss in Eq.~(8). The term $-i\lambda\gamma\eta_k\sigma_z\Gamma$ is balanced on-site gain and loss. All remaining terms are Hermitian hoppings. The four interpair hoppings enclose a synthetic flux $\pi$ in each plaquette. Because $U$ acts only within a row pair, it preserves the spectrum and the total density on each pair.

\needspace{7\baselineskip}
\subsection{Mode-resolved chains and the role of the synthetic flux}

Every block acts through the same transverse matrix $M$, so the exact mode decomposition is preserved. The two basis states in Fig.~4(b) are $|c_k\rangle=|k\rangle\otimes U|1\rangle$ and $|d_k\rangle=|k\rangle\otimes U|2\rangle$, where $|1\rangle,|2\rangle$ are the odd and even rows within a pair. In this basis, the effective chain associated with an SSH end state has hoppings $t_e e^{\pm sh\eta_k}$ within pair $k$ and $t'$ between pairs. The random walk advances only across the intrapair hopping,
\begin{equation}
X_{2k}=X_{2k-1}+h\eta_k,
\qquad
X_{2k+1}=X_{2k}.
\label{S:pairwalk}
\end{equation}
We choose $t'=t_e$, so the rescaled chain is uniform. Under $\mathrm{PBC}_y$ with zero net imaginary gauge field, every boundary state derived from the same SSH end state has pair density
\begin{equation}
P_k\propto e^{2sX_{2k-1}}+e^{2sX_{2k}}.
\label{S:pairenv}
\end{equation}
The full diagonalization in Fig.~4 gives a real spectrum under $\mathrm{OBC}_y$, the exact boundary-state probability densities, a boundary pair IPR that levels off, and a bulk pair IPR proportional to $1/L_y$ up to $L_y=512$.

The interpair matrix $C$ in Eq.~(8) becomes $t'|1\rangle\langle 2|$ in the rotated basis. Two comparisons probe the role of these interpair hoppings. A single hopping in the physical row basis leaves random diagonal terms $\mp\lambda\eta_k\mu_j$ in each effective chain. At $L_y=512$, its mean bulk pair IPR is about 0.19, and nearly all boundary eigenvalues are complex. The boundary pair IPR decreases over the sizes studied [Fig.~4(c),(e)].

If the four interpair amplitudes are made real at fixed magnitude, $C_0=t'|+\rangle\langle+|$ with $|\pm\rangle=(|1\rangle\pm|2\rangle)/\sqrt{2}$. Flipping $|-\rangle$ in the pairs with $\eta_k=-1$ removes the disorder and preserves the pair density. For an open chain of $K=L_y/2$ pairs, the longitudinal modes are standing waves with $k_m=\pi m/(K+1)$. The two eigenvalue branches associated with an SSH end state become complex when $|t+t'\cos k_m|<\lambda\gamma'$. At $L_y=512$, this holds for about one third of the modes, while the bulk and boundary pair IPRs agree with the standing-wave value. Both comparisons use the parameters of Fig.~3 and $t'=t_e$, with $\sum_k\eta_k=0$. The realization in Fig.~4(c),(d) was chosen to show both extrema away from the ends.

\FloatBarrier
\section{Edge-confined nonreciprocity in coupled SSH rows}
\label{sm:edge}

\begin{figure}[!h]
\centering
\includegraphics[width=0.90\textwidth]{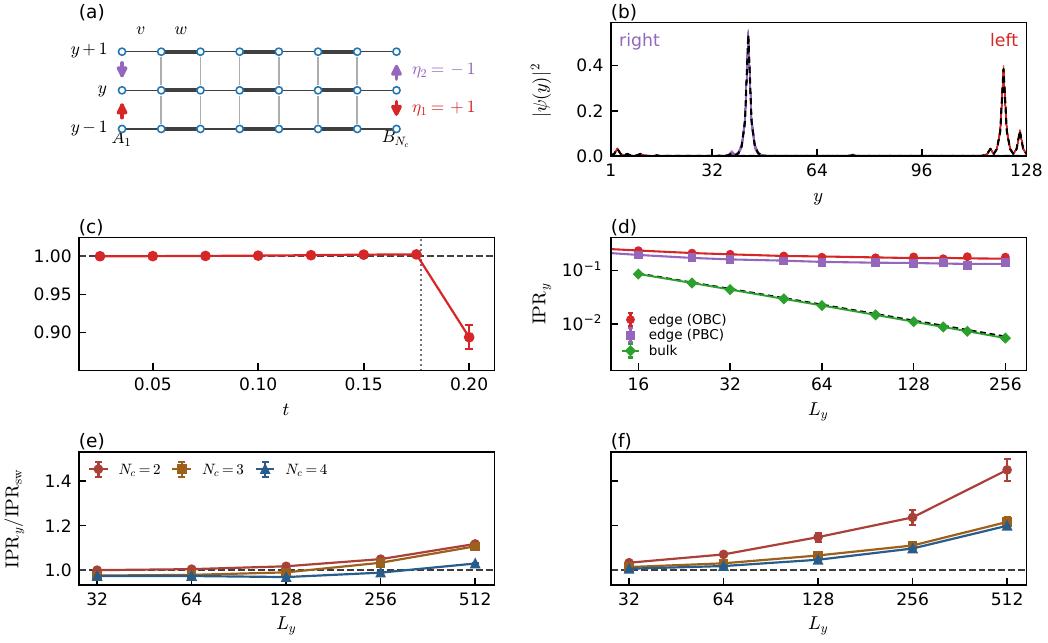}
\caption{(a) Three rows of Eq.~\eqref{S:Hedge}. Arrows indicate the direction of the larger hopping amplitude on each edge. (b) Boundary-state densities normalized on the dominant edge site for one $N_c=16$, $L_y=128$ realization under $\mathrm{PBC}_y$. Dashed curves are the projected probability densities. (c) Fitted logarithmic-density slope divided by the projected slope. The vertical dotted line marks the onset of clean band overlap. (d) Boundary-state and bulk-state IPR. Solid boundary curves give the projected results. (e),(f) Bulk IPR divided by the standing-wave value $\ipr_{\rm sw}=3/[2(L_y+1)]$ for opposite and identical nonreciprocal orientations at the two edges, shown on identical scales. The horizontal dashed line at 1 denotes standing-wave scaling.}
\label{fig:Sedgeprof}
\end{figure}

\subsection{Projected description of the boundary states}

We next place a standard SSH chain within every row and restrict random nonreciprocity to its two outermost sites. All rows and transverse modes remain coupled in a single lattice, with Hamiltonian
\begin{align}
H_{\rm edge}={}&\sum_y |y\rangle\langle y|\otimes\Hssh
+\sum_y\bigl(|y{+}1\rangle\langle y|\otimes T_y^R
+|y\rangle\langle y{+}1|\otimes T_y^L\bigr),\nonumber\\
T_y^R={}&tI+t(e^{h\eta_y}-1)P_L+t(e^{-h\eta_y}-1)P_R,
\qquad
T_y^L=T_y^R\big|_{h\to-h},
\label{S:Hedge}
\end{align}
where $P_L=|A_1\rangle\langle A_1|$ and $P_R=|B_{N_c}\rangle\langle B_{N_c}|$. The same sign $\eta_y$ is used on both edges, with opposite directions of nonreciprocity. Every other interrow hopping is reciprocal, and there is no gain or loss [Fig.~\ref{fig:Sedgeprof}(a)].
The numerical calculations use $v=0.3$, $w=1$, $t=0.1$, and $h=0.69$. In Fig.~\ref{fig:Sedgeprof}(d), the widths are $N_c=12$ for $L_y\leq32$, $14$ for $L_y=48,64$, $16$ for $L_y=96,128$, $20$ for $L_y=160,192$, and $24$ for $L_y=256$. For $L_y=(16,24,32,48,64,96,128,160,192,256)$, the realization counts are $(2000,1500,1000,600,400,200,120,64,48,24)$. At each $t$, panel (c) combines four realizations for each of five widths $N_c\geq12$. Panels (e) and (f) keep $N_c=2,3,4$ fixed and average 16 realizations per point.

Without disorder, each SSH eigenmode of energy $\varepsilon_j$ generates a band $\varepsilon_j+2t\cos k_y$. The boundary bands remain inside the bulk gap when
\begin{equation}
4t<\varepsilon_{\min}-\delta.
\label{S:gap}
\end{equation}
This separation suppresses mixing between boundary and bulk states. Let $\rho=|\langle A_1|L\rangle|^2$ be the probability of the left end state on the edge site. To leading order,
\begin{equation}
\rho\simeq\frac{1-(v/w)^2}{1-(v/w)^{2N_c}}.
\label{S:rho}
\end{equation}
Projecting $T_y^{R,L}$ onto a transverse eigenmode $|\alpha\rangle$ gives $t_{\alpha,y}^{R,L}=\langle\alpha|T_y^{R,L}|\alpha\rangle$. The leading projected description retains these diagonal matrix elements, while the off-diagonal elements generate the residual mixing between transverse modes analyzed below.

For the left end state, the projection gives
\begin{equation}
t_y^{R,L}=t\left[1+\rho(e^{\pm h\eta_y}-1)\right]
=\widetilde t_e e^{\pm\widetilde h\eta_y},
\quad
\widetilde t_e=t\sqrt{a_+a_-},
\quad
\widetilde h=\frac12\ln\frac{a_+}{a_-},
\label{S:edgeeff}
\end{equation}
where $a_\pm=1+\rho(e^{\pm h}-1)$. The right end state has the opposite sign. Its leading longitudinal amplitudes therefore have the same form as Eq.~\eqref{S:obcsol}, with $X_y$ replaced by $\widetilde X_y=\widetilde h\sum_{\ell<y}\eta_\ell$.

A bulk mode has equal probabilities $\rho_b$ on the two edge sites by mirror symmetry, so the random parts cancel within the projected mode:
\begin{equation}
t_{b,y}^R=t_{b,y}^L
=t\left[1+2\rho_b(\cosh h-1)\right].
\label{S:Jb}
\end{equation}
This cancellation explains the near-standing-wave bulk scaling at moderate sizes. Residual coupling between different transverse modes controls the deviations from the projected description.

\subsection{Accuracy and finite-size scaling}

Residual transverse-mode mixing controls the accuracy of the projected description. The gap in Eq.~\eqref{S:gap} suppresses boundary--bulk transitions; as $t$ enters the band-overlap region, the fitted boundary slope departs from the projected result [Fig.~\ref{fig:Sedgeprof}(c)]. With $V_y^{R,L}=T_y^{R,L}-tI$, the matrix element between bulk modes $b,b'$ is
\begin{equation}
\langle b|V_y^{R,L}|b'\rangle
=t\langle A_1|b\rangle\langle A_1|b'\rangle
\left[(e^{\pm h\eta_y}-1)+p_bp_{b'}(e^{\mp h\eta_y}-1)\right],
\label{S:bulkbulk}
\end{equation}
where $p_b=\pm1$ is the mirror parity. Equal-parity couplings are reciprocal and independent of $\eta_y$. Opposite-parity couplings are random and nonreciprocal, but decrease with width because the boundary amplitude of an extended transverse mode vanishes.

The finite-width splitting $\delta$ couples the left and right SSH end states and remains perturbative in the rescaled basis when
\begin{equation}
\delta\exp(\widetilde X_{\max}-\widetilde X_{\min})\ll \widetilde t_e.
\label{S:edgecoupling}
\end{equation}
The exponential decrease of $\delta$ with width can offset the $O(\sqrt{L_y})$ growth of the walk range. Full diagonalization at $N_c=16$, $L_y=128$ gives a logarithmic-density slope within $0.2\%$ of $2\widetilde h/h$; at $L_y=8N_c$, the correlation with the projected walk rises from 0.66 to 0.99 as $N_c$ grows from 4 to 24.

At fixed $N_c=2$--$4$, the mean bulk IPR decreases with $L_y$ for both edge orientations. The ratio to $\ipr_{\rm sw}$ remains close to one for opposite directions, especially at $N_c=4$ [Fig.~\ref{fig:Sedgeprof}(e)], but rises more clearly when both edges have the same direction [Fig.~\ref{fig:Sedgeprof}(f)].

\FloatBarrier
\section{Finite-size extension to a Haldane strip}
\label{sm:haldane}

\setlength{\intextsep}{7pt plus 2pt minus 2pt}
\begin{figure}[!b]
\centering
\includegraphics[width=0.78\textwidth]{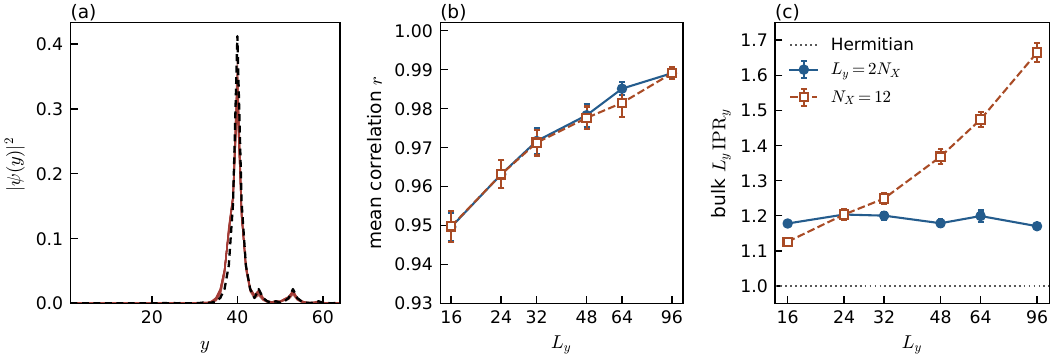}
\caption{(a) Left-edge densities in the central gap for one $N_X=32$, $L_y=64$ sample; dashed: common fit. (b) Mean correlation. (c) Bulk $L_y\ipr_y$ for the two scaling paths; dotted: Hermitian result. Panels (b),(c) average 16 samples per point.}
\label{fig:Shaldane}
\end{figure}

For a translation-invariant strip, the Bloch Hamiltonian is
\begin{equation}
h(k_y)=h_0+Te^{ik_y}+T^\dagger e^{-ik_y},
\label{S:haldaneBloch}
\end{equation}
where $h_0$ acts within a row and $T$ couples neighboring rows. In a clean two-dimensional parent with a common eigenbasis of $h_0$, $T$, and $T^\dagger$ at each $k_x$, every isolated band projector is independent of $k_y$. Its Berry curvature and Chern number then vanish. For the Haldane strip with 12 zigzag columns, $\|[h_0,T]\|/(\|h_0\|\|T\|)=0.27$.

The clean strip has nearest-neighbor hopping $t_1=1$, next-nearest-neighbor hopping $t_2=0.2e^{\pm i\pi/2}$, and zero sublattice mass. Gain and loss of strength $\gamma=0.5$ are added on the outer zigzag columns,
\begin{equation}
H=H_{\rm Haldane}
+\sum_{i\in\mathrm{edges}}s_i\,i\gamma\eta_{y(i)}|i\rangle\langle i|,
\label{S:haldane}
\end{equation}
where $s_i=+1$ on A and $-1$ on B, with $\sum_y\eta_y=0$ along the periodic direction. A state is classified as a chiral edge state when more than half of its total probability lies on the two outer columns of one edge.

For a single chiral edge state with group velocity $v_e$ and projected potential $i\gamma_{\rm eff}\eta_y$, the continuum solution gives
\begin{equation}
|\psi(y)|^2\propto\exp\left(2\gamma_{\rm eff}X_y/v_e\right),\qquad X_y=\sum_{\ell<y}\eta_\ell.
\label{S:chiralwalk}
\end{equation}
Fig.~\ref{fig:Shaldane}(a) shows the probability density obtained by full diagonalization. For $|\operatorname{Re}E|<0.8\Delta$, with $\Delta$ the clean half-gap, the mean correlation between logarithmic edge density and $X_y$ rises from 0.95 to 0.99 for $L_y=16$--96 [Fig.~\ref{fig:Shaldane}(b)]. The correlation decreases near the bulk bands. Bulk $L_y\ipr_y$ stays between 1.17 and 1.20 at fixed $L_y/N_X=2$. It rises from 1.13 to 1.67 at $N_X=12$ [Fig.~\ref{fig:Shaldane}(c)]. The contrast between these two finite-size sequences is consistent with reduced residual mode mixing at larger width, but it does not establish an extended bulk at arbitrary fixed width.

\FloatBarrier
\end{document}